\PassOptionsToPackage{numbers,sort&compress}{natbib}
\PassOptionsToPackage{hyphens}{url}
\RequirePackage{amsmath}
\documentclass[sigconf, screen, nonacm]{acmart}

\usepackage{siunitx}
\DeclareSIUnit\transfer{T}

\usepackage{graphicx} %
\usepackage{pifont}

\usepackage{tikz}
\usepackage{xspace}
\usepackage{subcaption}  %
\hypersetup{hidelinks}
\usepackage{cleveref}
\newcounter{constraintrow}
\crefname{constraintrow}{constraint}{constraints}
\Crefname{constraintrow}{Constraint}{Constraints}

\newcommand{\crow}[1]{\refstepcounter{constraintrow}\theconstraintrow\label{#1}}
\usepackage{csquotes} %
\usepackage{algorithm}
\usepackage{algpseudocode}
\usepackage{array}
\newcolumntype{H}{>{\setbox0=\hbox\bgroup}c<{\egroup}@{}}

\usetikzlibrary{arrows.meta, fit, backgrounds, positioning, calc, decorations.pathreplacing}

\definecolor{stHw}{HTML}{2E7D5B}
\definecolor{stTile}{HTML}{2C6FAD}
\definecolor{stMap}{HTML}{B36B00}
\definecolor{cycAccent}{HTML}{C0392B}
\input{comments.tex}

\newcommand{\thiscompiler}{CNMSearch\xspace}
\newcommand{\cinmcompiler}{Cinnamon\xspace}

\newcommand{\xtimes}{\,$\times$\xspace}
\newcommand{\cinm}{\texttt{cinm}\xspace}
\newcommand{\cnm}{\texttt{cnm}\xspace}
\newcommand{\linalg}{\texttt{linalg}\xspace}

\newcommand{\upmemdialect}{\texttt{upmem}\xspace}
\newcommand{\upmem}{UPMEM\xspace}
\newcommand{\prim}{PrIM\xspace}
\newcommand{\atim}{ATiM\xspace}

\newcommand{\eg}{e.g.\xspace}

\title{\thiscompiler: Residency-Preserving Whole-Program Compilation for Compute-Near-Memory Systems}

\author{Clément Fournier}
\email{clement.fournier@tu-dresden.de}
\orcid{0000-0002-5661-3004}
\affiliation{%
  \institution{TU Dresden}
  \city{Dresden}
  \country{Germany}}

\author{Georg Maximilian Kunze}
\email{georg\_maximilian.kunze@tu-dresden.de}
\orcid{0009-0001-8909-4933}
\affiliation{%
  \institution{TU Dresden}
  \city{Dresden}
  \country{Germany}}

\author{Jeronimo Castrillon}
\email{jeronimo.castrillon@tu-dresden.de}
\orcid{0000-0002-5007-445X}
\affiliation{%
  \institution{TU Dresden}
  \city{Dresden}
  \country{Germany}}

\author{Asif Ali Khan}
\email{asif.khan@uni-paderborn.de}
\orcid{0000-0002-5130-9855}
\affiliation{%
  \institution{Paderborn University}
  \city{Paderborn}
  \country{Germany}}

\newcommand{\eoneSampleSpaceSizeMin}{280}
\newcommand{\eoneSampleSpaceSizeMax}{1,345,796}

\newcommand{\atimTuneTrials}{1000}

\newcommand{\atimPickBudgetPct}{71}
\newcommand{\atimWithinOnePctBudgetPct}{65}
\newcommand{\searchConcurrentCount}{32}

\newcommand{\searchConcurrentSeconds}{3}

\newcommand{\searchAloneOverAtimX}{23.9}

\newcommand{\singleOpOverAtimMatrixPct}{13}

\newcommand{\singleOpOverAtimVectorPct}{7}

\newcommand{\singleOpOverAtimAllPct}{11}

\newcommand{\singleOpOverAtimAllCount}{26}
\newcommand{\singleOpOverAtimAllWithinPct}{5}
\newcommand{\singleOpOverAtimAllWorstFn}{geva 4\,MB}
\newcommand{\singleOpOverAtimAllSlowerCount}{4}
\newcommand{\singleOpOverAtimScheduleMatrixPct}{-1}

\newcommand{\singleOpOverAtimScheduleVectorPct}{6}

\newcommand{\singleOpOverAtimScheduleAllPct}{2}

\newcommand{\singleOpSeedFns}{26}
\newcommand{\singleOpSeedsAgreeFns}{23}

\newcommand{\singleOpSeeds}{16}
\newcommand{\singleOpSeedsSplitMaxConfigs}{2}

\newcommand{\singleOpVectorOverCpuX}{3.2}
\newcommand{\singleOpRedLargestOverCpuX}{51.7}
\newcommand{\singleOpVectorOverCpuWithInputsX}{0.94}
\newcommand{\singleOpRedLargestOverCpuWithInputsX}{2.3}
\newcommand{\singleOpVectorAtimOverCpuX}{3.0}
\newcommand{\singleOpRedLargestAtimOverCpuX}{48.9}
\newcommand{\singleOpVectorAtimOverCpuWithInputsX}{0.95}
\newcommand{\singleOpRedLargestAtimOverCpuWithInputsX}{2.5}
\newcommand{\singleOpRedLargestMB}{512}
\newcommand{\fidelityKernelMape}{10}
\newcommand{\fidelityTransferMape}{28}
\newcommand{\fidelityTransferShare}{18}
\newcommand{\fidelityRho}{0.98}
\newcommand{\fidelityRhoMin}{0.93}
\newcommand{\fidelityTopCount}{15}
\newcommand{\fidelityRhoTop}{0.62}
\newcommand{\fidelityRhoTopMin}{$-$0.49}
\newcommand{\fidelityRhoTopMax}{0.97}
\newcommand{\fidelityFunctions}{26}
\newcommand{\fidelityPickExact}{15}
\newcommand{\fidelityPickTies}{18}

\newcommand{\fidelityPickRegretMax}{18}

\newcommand{\multiOpTotalGraphSpeedupMaxX}{11.7}

\newcommand{\multiOpCellsAlwaysEvictingCount}{24}

\newcommand{\multiOpPerOpSpreadEvictedX}{1.14}
\newcommand{\multiOpGraphSpreadEvictedX}{1.02}

\newcommand{\multiOpMvOverCpuX}{2.3}

\newcommand{\multiOpKernelPerOpSpeedupEvictedPct}{35}

\newcommand{\multiOpTotalGraphSpeedupEvictedX}{6.6}
\newcommand{\eToEModelCount}{5}

\newcommand{\eToEOverPimLlmX}{3.7}

\newcommand{\eToEOverOptiPimBestX}{1.3}

\newcommand{\eToEOverOptiPimBestMaxX}{1.6}

\newcommand{\eToELadderOptiPimX}{0.11}

\newcommand{\eToELadderHostFallbackX}{0.86}
\newcommand{\eToELadderHostFallbackHostOnlyX}{1.04}
\newcommand{\eToELadderOurCostModelX}{0.86}

\newcommand{\eToELadderSharedGroupsX}{1.04}

\newcommand{\eToELadderMakespanX}{1.15}

\newcommand{\eToEHostBesideDpusSlowdownX}{1.22}
\newcommand{\eToEHostBesideDpusSlowdownMinX}{1.04}
\newcommand{\eToEHostBesideDpusSlowdownMaxX}{1.32}
\newcommand{\eToEMakespanOverSharedPct}{11}

\newcommand{\eToEMakespanOverSharedMaxPct}{28}
\newcommand{\eToEMakespanOverSharedMaxModel}{Llama-2 7B}
\newcommand{\eToEOverOptiPimPublishedX}{10}
\newcommand{\eToESequentialMinX}{0.88}
\newcommand{\eToESequentialMaxX}{1.06}
\newcommand{\eToEOffloadedShareMinX}{0.37}
\newcommand{\eToEOffloadedShareMaxX}{1.15}
\newcommand{\eToEOffloadedOps}{96--97}
\newcommand{\eToEPlaceableOps}{161}

\newcommand{\eToEMeasuredOverCpuX}{1.1}
\newcommand{\eToEMeasuredOverCpuMinX}{0.96}
\newcommand{\eToEMeasuredOverCpuMaxX}{1.30}

\newcommand{\eToEComposedErrMaxPct}{4}
\newcommand{\eToEHostBesideMaxX}{1.29}
\newcommand{\eToEHostBesideMaxModel}{Llama-2 7B}

\newcommand{\eToEBudgetMaxX}{1.34}
\newcommand{\eToEBudgetBeatsAllDpus}{256}

\newcommand{\eToEBudgetResidentGB}{6.2}
\newcommand{\eToEBudgetMramPct}{4}

\newcommand{\eToEBudgetOptiPimBehindMinX}{5}
\newcommand{\eToEBudgetOptiPimBehindMaxX}{7}
\newcommand{\eToEAllocMinutes}{1.8}

\newcommand{\eToESearchesPerModel}{24}

\newcommand{\eToEAtimPerClassHours}{1.6}
\newcommand{\eToEAtimPerClassMaxHours}{1.9}
\newcommand{\eToEAllocOverAtimX}{42}
\newcommand{\whatIfServerX}{0.80}
\newcommand{\whatIfServerOffloadX}{1.4}
\newcommand{\whatIfTodayMaxX}{1.03}
\newcommand{\whatIfTwoMinX}{1.08}
\newcommand{\whatIfTwoMaxX}{1.20}

\newcommand{\whatIfEightMinX}{1.7}
\newcommand{\whatIfEightMaxX}{2.2}
\newcommand{\whatIfSixteenMaxX}{2.9}
\newcommand{\whatIfPoints}{77}
\newcommand{\whatIfOptimal}{73}
\newcommand{\whatIfSolveCapS}{180}
\newcommand{\whatIfMaxGapPct}{2.1}
\newcommand{\whatIfHostErrPct}{4.5}
\newcommand{\rollingUnrolledNodes}{161}
\newcommand{\rollingRolledNodes}{6}

\newcommand{\rollingUnrolledMinutes}{4}
\newcommand{\rollingRolledMaxSeconds}{0.1}
\newcommand{\rollingUnrolledMinMinutes}{4}
\newcommand{\rollingUnrolledMaxMinutes}{5}

\newcommand{\hostPeakTops}{2.1}
\newcommand{\hostDramGBps}{38.4}

\newcommand{\hostEff}{0.59}
\newcommand{\hostEffCalibMB}{8}
\newcommand{\hostEffCalibKernels}{10}
\newcommand{\hostEffCalibLo}{0.81}
\newcommand{\hostEffCalibHi}{0.97}
\newcommand{\hostEffCalibMedian}{0.82}

\newcommand{\hostEffStableLo}{0.59}
\newcommand{\hostEffStableHi}{1.00}

\newcommand{\gateClasses}{142}

\newcommand{\gateScreenHostKept}{121}
\newcommand{\gateScreenOffloadLoses}{9}

\newcommand{\gateProfiledOffloadLoses}{9}

\newcommand{\gateProfiledLosesPredMinX}{0.61}
\newcommand{\gateProfiledLosesMeasMaxX}{1.58}
\newcommand{\gateProfiledLosesMaxMs}{0.53}

\begin{document}

\begin{abstract}
  Compute-near-memory (CNM) systems place compute units next to DRAM banks, and memory vendors now build them, from UPMEM's PIM-enabled DIMMs to Samsung's AxDIMM and SK hynix's AiMX.
  Their advantage over the host CPU depends on how much of an operator's data is already resident on the compute units that execute it, because sending that data to the device is no faster than the CPU reading it from memory.
  Existing compilers decide offloading separately from core allocation, and most of them tune each operator in isolation, overlooking opportunities to retain data across operators.
  As a result, weights may be evicted and redistributed between consecutive operators, introducing data transfers that can outweigh the benefits of computation near memory.%

  We present \thiscompiler, an MLIR-based compiler that jointly allocates device cores across the entire program, enables operators to share core groups to keep their weights resident, and offloads operators only when doing so is beneficial under the resulting allocation.
  To make this practical, \thiscompiler estimates the latency of each operator at every core count without running it on the device, by searching a schedule space derived from the operator against a cost model that accounts for host--device transfers.
  We evaluate \thiscompiler on a real UPMEM system across multiple workloads.
  On single-operator benchmarks, the kernels it generates are on average \singleOpOverAtimAllPct\% faster than those of the ATiM autotuner, which measures every candidate on the device, and at worst \singleOpOverAtimAllWithinPct\% slower.
  On end-to-end transformer models, where OptiPIM's allocation runs at \eToELadderOptiPimX\xtimes{} the speed of the host CPU and PIM-LLM's keeps every layer on the host, the binaries of \thiscompiler are up to \eToEMeasuredOverCpuMaxX\xtimes faster than the host (\eToEMeasuredOverCpuX\xtimes on average), a gain that comes mostly from running host and device concurrently.
\end{abstract}

\maketitle

\section{Introduction}\label{sec:intro}
Compute-near-memory (CNM) systems bring computations closer to the memory to reduce moving data to and from the CPU~\cite{mutlu2022ModernPrimerProcessing}.
Memory vendors have built several such devices~\cite{khan2024LandscapeComputenearmemoryComputeinmemory}, including HBM-PIM~\cite{lee2021HardwareArchitectureSoftware} and AxDIMM~\cite{ke2022axdimm} from Samsung, and AiM~\cite{lee2022GDDR6AcceleratorInMemory} from SK hynix, whose AiMX card attaches it to servers over PCIe~\cite{kwon2023aimx}.
\upmem's PIM-enabled DIMMs~\cite{devaux2019TrueProcessingMemory} were the first commercially available CNM devices and have since been studied widely, from benchmark suites~\cite{gomezluna2021prim} to libraries and compilers~\cite{chmielewski2025UPMEMUnleashedSoftware,kim2025AcceleratingLLMsUsing,shin2025ATiMAutotuningTensor,cinm2024}.
Unlike the fixed-function units of HBM-PIM, AxDIMM and AiM, \upmem places general-purpose cores next to the DRAM banks.
Each core accesses its own bank over on-chip bus, so thousands of cores together reach an aggregate bandwidth far beyond what the host can draw through the off-chip channel~\cite{gomezluna2021prim}.
On devices that sit beside the host's memory, such as \upmem, AxDIMM and AiMX, the data must still reach the banks, however, and it comes from host memory, so moving it to the device cannot be faster than moving it to the CPU.

\begin{figure}[t]
  \centering
  \includegraphics[width=\columnwidth]{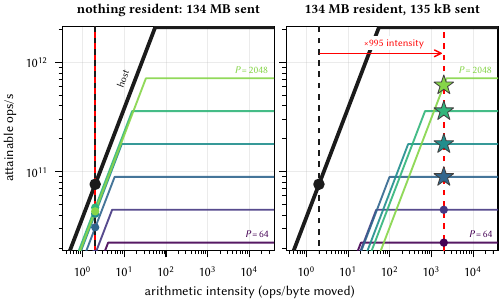}
  \Description{Two log-log roofline plots of attainable operations per second against arithmetic intensity. Each shows the host roofline in black and UPMEM rooflines for core counts from 64 to 2048. On the left, weights are sent at every call and the kernel sits at low intensity, below the host roofline for every core count. On the right, weights are resident, the kernel sits at a much higher intensity, and stars mark the core counts at which the device beats the host.}
  \caption{
    Rooflines of the host (black) and of \upmem at several core counts for a 134~MB 8-bit matrix-vector product from Llama-2 7B, with weights sent at every call (left) or resident on the device (right).
    The operator's arithmetic intensity does not change, but the memory that limits it does: DRAM for the host, the host--device transfer for the device.
    Resident weights no longer cross that transfer, so the same kernel sits at a higher intensity on the device (red dashed line) than on the host (black dashed line).
    The ridges of the device rooflines shift between the two plots because the effective transfer bandwidth depends on the amount of data moved, which differs by three orders of magnitude.
    Stars: core counts at which offloading is profitable even with transfers 10\% slower than modelled. %
  }
  \label{fig:roofline}
\end{figure}

On memory-bound operators, a CNM device can therefore only outperform the host if its operands remain \emph{resident} on the cores' banks across invocations, such as the weights of a neural network across inference iterations.
\Cref{fig:roofline} illustrates what this means for a matrix-vector product from Llama-2 7B.
When the weights are transferred with each call (left), the host CPU is always faster (irrespective of the core count).
When they are resident (right), the device reads them from local banks and can outperform the host once it uses more than 128 cores, the point at which its compute ceiling exceeds that of the host.
An offloaded operator therefore needs a minimum number of cores to beat the host, and those cores must keep its weights in their banks for as long as the program runs.

In a program, operators compete for these cores, yet existing compilers either ignore this competition or resolve it naively.
Kernel autotuners such as \atim~\cite{shin2025ATiMAutotuningTensor} optimize one operator at a time and leave whole programs out of scope.
PIM-LLM~\cite{kim2025AcceleratingLLMsUsing} compiles whole models, yet still tunes each operator in isolation and assigns it all of the device's cores. As a result, each operator's weights evict those of its predecessor, and while each kernel runs as fast as possible, the weights are transferred at every call and cannot be amortized.
OptiPIM~\cite{liu2025OptiPIM} does the opposite and assigns each operator a separate group of cores, so that all weights stay resident.
A transformer, however, has many operators, so each group ends up far below the core-threshold crossover of \Cref{fig:roofline}, and the operators are slower than on the host even with resident weights.
In both PIM-LLM and OptiPIM, the operators to offload are chosen before cores are allocated, so this choice cannot account for how many cores each operator will actually receive. %
Offloading and core allocation must therefore be decided jointly, i.e., an operator should be offloaded only if the cores it receives, with its weights kept resident, make it faster than on the host.

We present \thiscompiler, an MLIR-based compiler that jointly decides which operators to offload and how many cores to allocate to each, across the whole program.
It formulates these decisions as a single constraint program, which also determines which operators share a group of cores, and keeps on the host the operators that would not profit from CNM execution on the  cores available to them.
Operators that never run at the same time, such as the same projection in successive transformer layers, can share one group with their weights stacked in the group banks, so the device holds a few groups that are large enough for CNM execution to pay off, rather than many small ones.
The constraint program requires each operator's latency at every core count as input, and autotuning on the device would occupy it for hours per model (\Cref{sec:eval:cost}).
We instead derive a space of schedules from each operator's structure and search it against a cost model, without running any candidate on the device. %
Concretely, our contributions are as follows:
\begin{itemize}
  \item
    A whole-program core allocation for CNM devices that keeps the weights of every offloaded operator resident.
    A single constraint program decides which operators to offload, how to split the cores among them, and which of them share a group (\Cref{sec:residency-alloc}).
  \item
    Hardware-free latency estimation, using a schedule space derived from the indexing structure of operators and a cost model that accounts for host--device transfers.
    Its schedules match those ATiM finds by measuring on the device (\Cref{sec:estimation}).
    This lets us estimate every operator at every core count in reasonable time, so the constraint program can use these latencies directly, without a linear cost model.
  \item
    An evaluation of allocation strategies on a real \upmem system, showing that an allocation that assumes offloading pays loses to the host, and that checking this assumption, sharing core groups and overlapping host and device work are what make the device a net gain, with a gain that grows with the number of cores (\Cref{sec:eval:e2e:pim}).
  \item
    A comparison of CNM with a tuned host on the same server, on which our binaries are up to \eToEMeasuredOverCpuMaxX\xtimes faster than the host alone (\eToEMeasuredOverCpuX\xtimes on average), and which shows that most of the speedup comes from running the device and the host concurrently (\Cref{sec:eval:e2e:host}).
\end{itemize}

\section{Background}\label{sec:background}
This section provides background on CNM systems and the MLIR compiler infrastructure.
We use \upmem as a concrete target system, as it remains the only commercially available CNM system and which we can use for our validations.
Our approach is not specific to this system, and applies to any CNM device whose link to the host is no faster than the host's own DRAM.

\subsection{\upmem}
An UPMEM DIMM holds 128 DRAM processing units (DPUs), each attached to a \qty{64}{\mega\byte} DRAM bank (MRAM) and a \qty{64}{\kilo\byte} scratchpad (WRAM), and running up to 24 hardware threads (tasklets)~\cite{gomezluna2021prim}.
DPUs cannot directly communicate with each other.
The host scatters the inputs to their banks over the memory bus, launches a program on them, and gathers the results the same way.
Loading a program onto the DPUs takes about \qty{8}{\milli\second} on our system, more than the host needs to compute the matrix-vector product of \cref{fig:roofline} at its roofline (\qty{6.2}{\milli\second}), and nearly 5 times more than it takes 2048 DPUs to compute the same kernel.
Program loads must therefore be kept to a minimum.
The compute throughput and memory bandwidth available to an operator grow with the number of DPUs it runs on, and so does the bandwidth of its transfers, which also depends on how much data is moved.

\subsection{MLIR}
\label{subsec:mlir}
MLIR~\cite{lattner2021MLIRScalingCompiler} is a compiler framework for defining intermediate representations (IRs) at several levels of abstraction.
Its abstractions are packaged in \emph{dialects}, which group operations, types, attributes and other IR constructs that share an abstraction level.
Operations from different dialects can coexist in the same program, so a compiler is structured as a sequence of progressive lowerings, each rewriting operations of a higher-level dialect into lower-level ones until the program reaches LLVM IR or a target-specific representation.
A central dialect in current MLIR is \linalg, which models linear algebra kernels at a high level of abstraction, and is widely used as a middle-point between high level frontend dialects (\eg Torch, TOSA) and buffer-based loop dialects (\texttt{affine}, \texttt{scf})~\cite{vasilache2022ComposableModularCode}.

\cinmcompiler~\cite{cinm2024} builds on this framework to compile for compute-in- and near-memory devices. It lowers \linalg to its \cinm dialect, then to the \cnm dialect, which models a generic near-memory device as a grid of compute units that the host scatters data to and gathers results from, and finally to device dialects such as \upmemdialect. The offloading and mapping decisions in \cinmcompiler are left to the programmer.
\thiscompiler builds upon this infrastructure with a cost model that guides design-space exploration of each operator's schedules (\Cref{sec:estimation}), a whole-program resource allocator that decides which operators to offload and how to distribute cores among them (\Cref{sec:residency-alloc}), and an extended \cnm and \upmemdialect code generation that realizes these decisions (\Cref{sec:impl:codegen}).

\section{The \thiscompiler compiler}\label{sec:overview}

\begin{figure*}
  \centering
  \includegraphics[width=0.98\linewidth]{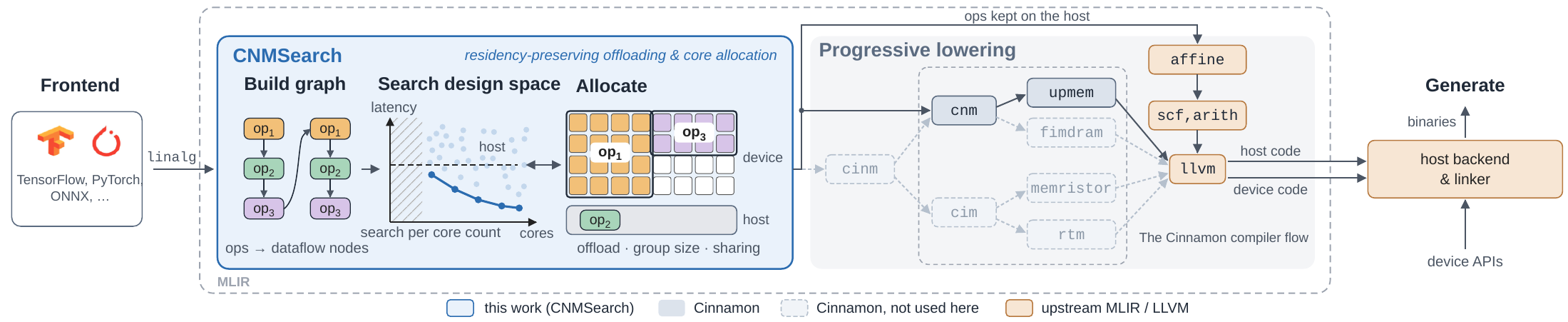}
  \Description{A left-to-right pipeline of compiler stages, from the input program through per-operator latency estimation and whole-program allocation down to UPMEM code generation.} %
  \caption{The compilation flow.
  Blue is this work; grey is reused from \cinmcompiler, with our extensions of the \cnm and \upmemdialect stages noted beneath them.}
  \label{fig:flow}
\end{figure*}

\Cref{fig:flow} presents a high-level overview of the \thiscompiler flow.
It takes the \linalg dialect as its entry point, to which programs from high-level frameworks such as PyTorch, TensorFlow and ONNX can be lowered through existing MLIR frontends (see \Cref{subsec:mlir}). Each \linalg operator is then wrapped into a dataflow node, so that the program becomes a graph of nodes.
A node runs either on the host or on a device and \thiscompiler models each device as an abstract machine: a grid of cores, each running several threads, with a memory hierarchy between the host and the compute cores.
A concrete device is described by an IR attribute as an instance of that machine.
The attribute implements a plugin interface that supplies the lowering flow, the parameters to search over and the constraints on them, and the latency cost model, so that \thiscompiler's passes do not depend on device specifics.
Our UPMEM plugin uses the \cnm and \upmemdialect lowerings of \cinmcompiler as its lowering flow. In the following sections, we explain the different components of the \thiscompiler pipeline.

\subsection{Single-operator scheduling}
\label{sec:estimation}

To schedule an operator on a given number of cores, \thiscompiler builds the space of its feasible configurations and searches it with Bayesian optimization, scoring each candidate with a cost model instead of running it on the device.

\subsubsection{Design space construction}
\label{sec:linalg-lowering}
We view an operator, a \linalg operation in MLIR, as a loop nest over an iteration space, where each loop $d$ has an extent $N_d$ and is either parallel or a reduction, and each operand $o$ is indexed by a subset $\mathcal{D}_o$ of the loops.
The matrix--vector product $y = A\,x$ of \Cref{fig:roofline}, for instance, loops over rows $m$ (parallel) and columns $k$ (reduction); $A$ is indexed by both, $x$ by $k$ and $y$ by $m$.
The target is described as in \cnm~\cite{cinm2024}, by $P$ cores of $T$ threads each and $L$ memory levels, ordered from the one furthest from the cores inwards, each with a capacity $C_l$ and a transfer granularity $g_l$ in bytes.
On \upmem, the cores are DPUs and the threads tasklets ($T \le 24$), and the two levels are MRAM (\qty{64}{\mega\byte}) and WRAM (\qty{64}{\kilo\byte}); transfers from the host are left to the cost model.

To run on this machine, the iteration space is cut into one outermost tile per thread, and each tile is cut again at every inner memory level.
A configuration has a parameter for the tile size $t_d^l$ of each loop at each level, the counts $P$ and $T$, and the order in which outermost tiles are dealt to cores and threads, which decides the loops split across cores and those split across the threads of a core.
For $y = A\,x$, splitting $m$ across cores gives each DPU a block of rows of $A$, while splitting $k$ across threads turns each dot product into partial sums.

\begin{table}
  \centering
  \caption{The constraint system derived for a \texttt{linalg} operator on a target with $L$ memory levels.
  $t_d^l$ is the tile size of iteration dimension $d$ at memory level $l$ and $N_d$ the dimension's extent; $\mathcal{D}_o$ is the set of dimensions indexing an operand $o$ and $W_o$ its element width; $C_l$ and $g_l$ are a level's capacity and transfer granularity, $S$ the per-thread stack reserve, and $P$ and $T$ the core and thread counts.}
  \label{tab:constraints}
  \small
  \begin{tabular}{@{}c c@{}}
    \toprule
    & Constraint \\
    \midrule
    \crow{crow:nest}     & $t_d^1 \mid N_d$, \quad $t_d^l \mid t_d^{l-1}$ \\[2pt]
    \crow{crow:fill}     & $\prod_{d} N_d / t_d^1 = P T$ \\[2pt]
    \crow{crow:capacity} & $T \bigl( S + \sum_{o} W_o \prod_{d \in \mathcal{D}_o} t_d^l \bigr) \le C_l$ \\[2pt]
    \crow{crow:granule}  & $g_l \mid W_o \prod_{d \in \mathcal{D}_o} t_d^l$, \quad $l < L$, \quad $\mathcal{D}_o \neq \emptyset$ \\[2pt]
    \crow{crow:bounds}   & $P_{\min} \le P \le P_{\max}$, \quad $T_{\min} \le T \le T_{\max}$ \\
    \bottomrule
  \end{tabular}
\end{table}

\Cref{tab:constraints} lists the feasibility constraints we derive between these parameters from the operator and the target.
Tiles nest, so each tile size divides the one of the level above (constraint~\ref{crow:nest}), and there is exactly one outermost tile per thread (constraint~\ref{crow:fill}).
When a reduction loop is split, each thread computes a partial result and the host merges them; for floating-point accumulators we forbid this, unless the user allows reassociation.
At every level, each of a core's $T$ threads holds its own tile of every operand plus a stack reserve $S$, and all of it must fit in the level (constraint~\ref{crow:capacity}).
This overestimates the footprint where threads of the same core could share an operand, but whatever the lowering later shares then still fits.
Finally, tiles moved between levels must be multiples of the transfer granularity (constraint~\ref{crow:granule}), and $P$ and $T$ stay within the bounds of the target (constraint~\ref{crow:bounds}).

Loop extents must be known at compile time, and operands must be indexed by loop variables directly, not by sums such as the $i+j$ of a convolution; this covers the elementwise operators, reductions and matrix products of our workloads.
We express the constraints in a small typed DSL, and the Gecode solver~\cite{schulte2006gecode} enumerates their solutions, following Willemsen et al.~\cite{willemsen2025EfficientConstructionLarge}.

\subsubsection{Bayesian schedule search}\label{sec:impl:search}
On our single-operator benchmarks, the feasible spaces hold from \eoneSampleSpaceSizeMin{} to \eoneSampleSpaceSizeMax{} configurations, too many to score one by one.
We search them with Bayesian optimization derived from BaCO~\cite{hellsten2023BaCOFastPortable}, from which we borrow the encoding of permutation-valued parameters and the logarithmic transform of tile sizes.
For each configuration it visits, the framework clones the node from a checkpoint taken after its parameters were declared, applies the backend's lowering to the clone with those parameter values, and hands the result to the cost model.

\subsubsection{Cost model}\label{sec:impl:costmodel}
The cost model is supplied by the device plugin and maps each candidate, a fully lowered program, to an estimated latency, so it can be an analytical model, a simulator or even a measurement on the device.
For \upmem, we pass the kernels of the optimized IR to CoMoNM~\cite{farzaneh2025comonm}, a DPU kernel cost model that accounts for effects such as tasklet contention on DMA transfers and the execution pipeline of \upmem.

CoMoNM does not cover the host$\leftrightarrow$device transfers, which are explicit in the \upmemdialect dialect IR, so we model them with a regression tree that predicts the latency of a scatter or gather from its size and DPU count.
We calibrate it once on the target machine.

\begin{figure}
  \includegraphics[width=\columnwidth]{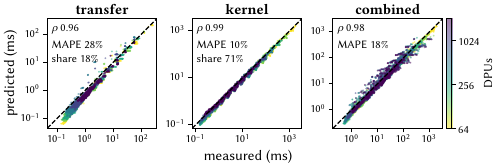}
  \Description{Scatter plot of predicted against measured latency for our cost model. Points lie close to the diagonal.}
  \caption{Predicted against measured latency of 300 random configurations per benchmark: transfer model (left), kernel model (center) and combined (right).}\label{fig:eval:fidelity}
\end{figure}

\Cref{fig:eval:fidelity} compares both models with measurements on 300 configurations drawn uniformly from the space of each single-operator benchmark of \Cref{sec:eval:singleop}.
The kernel model fits closely, with a mean absolute percentage error (MAPE) of \fidelityKernelMape\%.
The transfer model is noisier (MAPE \fidelityTransferMape\%), but transfers account for only \fidelityTransferShare\% of the measured time, since most operands are resident.

\subsection{Residency-preserving allocation}\label{sec:residency-alloc}

An offloaded operator outperforms the host only if it runs on enough cores with its weights resident, and the operators of a program compete for these cores (\Cref{sec:intro}).
We therefore choose the allocation over the whole program, so that every offloaded node keeps its weights and program on the device.%

\subsubsection{Definitions}
An operand of a node is \emph{static} when it holds the same data on every inference, either a compile-time constant or a program input the frontend annotates as static.
A node is \emph{pinned} on a set of cores when its program and its static operands are written into their memory once and left there for the lifetime of the workload; its static operands are then \emph{resident}.
The $P_{\max}$ cores of the device are divided at compile-time into disjoint \emph{groups}.
An \emph{allocation} is a partial assignment of nodes to groups: a mapped node is pinned on a group, and an unmapped one runs on the host.
Two nodes \emph{share} a group when the allocation maps them to the same one. We call a set of nodes a \emph{class} when they agree on the operator, the operand shapes and element types, and which of their operands are static.
Those properties decide the cost of a configuration, so a search for a concrete configuration may be done once per class and used for all members. %
The allocation also needs to know what it costs a group to switch from running node $u$ to running node $v$, written $\textsc{Switch}(u, v)$.
On \upmem, the switch is free within a class and costs a program load, about \qty{8}{\ms}, across classes.
This is because our code generation fixes the thread count and hardcodes tiling factors in the binary, so two nodes can only share a binary if they belong to the same class.
It is not a property of the machine: the GEMM library of \mbox{PIM-LLM}~\cite{kim2025AcceleratingLLMsUsing} uses a generic kernel that receives its dimensions at run time, and a backend generating such kernels would report a free switch across every class the kernel covers.
A program load does not clear MRAM either, so classes that share a group keep their weights resident.

\subsubsection{The allocation problem}
We seek the allocation that minimizes the latency of one inference, the makespan of the dependency graph.
A node of class $c$ mapped to a group of $p$ cores costs $L_c(p)$, the best latency the search of \Cref{sec:linalg-lowering} finds for that class at that count, and an unmapped node costs $L_c(0)$, its latency on the host. 
Offloading is thus decided by the allocation itself, since whether an operator beats the host depends on the cores it receives (\Cref{fig:roofline}).
Nodes in different groups overlap wherever the graph allows.
Cores given to a group off the critical path are wasted, so only the groups on that path benefit from more of them.
Sharing a group is not free either: its nodes run one after another, even where the graph would let them overlap, so saving cores this way can lengthen the critical path, unless the graph already orders those nodes.

\subsubsection{Constraints on allocations}
Because a pinned node occupies its group for the entire workload, cores cannot be time-shared between groups. All groups together must fit on the device, regardless of when their nodes run.
With $P_g$ the number of cores in a group $g$, the allocation must satisfy%
\refstepcounter{constraintrow}\label{crow:gridcap}
\begin{equation*}
  \textstyle\sum_g P_g \le P_{\max}. \tag{\theconstraintrow}
\end{equation*}

Nodes that share a group must also fit in its memory together.
Their resident operands remain on the same cores simultaneously, so their footprints add up.
All other buffers are live only while their node runs, and since the nodes run one after another they can reuse the same space, so only the largest counts.
Let $R_v(l)$ and $D_v(l)$ denote the per-core resident and the dynamic footprint of node $v$ at level $l$, obtained by splitting the footprint of constraint~\ref{crow:capacity}. Every group $g$ must satisfy%
\refstepcounter{constraintrow}\label{crow:coresidency}
\begin{equation*}
  \textstyle\sum_{v \in g} R_v(l) + \max_{v \in g} D_v(l) \le C_l. \tag{\theconstraintrow}
\end{equation*}
Note that all constraints in \Cref{tab:constraints} ranges over one node except the last two, which bind across nodes.

\subsubsection{Decoupling nodes}
Constraints~\labelcref{crow:gridcap,crow:coresidency} couple every node, so in principle we could build a composed space and search it.
Such a space would be needlessly large though because the constraints involve each node only through its core count and its footprints, so the nodes' individual spaces are only loosely related.
We therefore proceed in two stages: first we profile each class (\Cref{alg:profile}), recording the best configuration it reaches at each core count, then solve the allocation over those profiles.

\begin{algorithm}[tbp]
\caption{Profiling the classes of a program graph.}
\label{alg:profile}
\small
\begin{algorithmic}[1]
  \Require nodes $\mathcal{V}$ partitioned into classes $\mathcal{C}$
  \ForAll{$c \in \mathcal{C}$} \Comment{in parallel}
    \State $S_c \gets$ design space for $c$
    \State $M_c \gets$ feasible values of $P$ in $S_c$
    \State $L_c(0) \gets$ latency of $c$ on the host (roofline estimate)
    \State $M_c \gets \{\, p \in M_c \;:\; \textsc{Roofline}_c(p) \text{ beats } L_c(0) \,\}$
    \ForAll{$p \in M_c$}
      \State $c_p \gets$ best config found by searching over $S_c[P=p]$
      \State $L_c(p) \gets$ latency of $c_p$
      \State $R_c(p, l), D_c(p, l) \gets$ resident and dynamic footprints of $c_p$
    \EndFor
  \EndFor
  \State \Return $\{L_c, R_c, D_c\}_{c \in \mathcal{C}}$
\end{algorithmic}
\end{algorithm}

The core counts a class admits are the $P$ values that constraints~\labelcref{crow:fill,crow:nest} leave feasible, and the searches at different counts and for different classes are independent, so they run in parallel.

Line 5 of \Cref{alg:profile} skips core counts at which the class cannot outperform the host, as described next.

\subsubsection{Offloading gate}\label{sec:impl:gate}
Profiling every class at every feasible core count would run far more searches than the allocation needs, so we filter the profiles of \Cref{alg:profile} before and after searching.
Before searching class $c$ at count $p$, we bound its device latency from below.
With $W_c$ the operations of the class and $B_c$ the bytes it must move per inference once its static operands are resident, no configuration at $p$ is faster than
\[
\underline{L}_c(p) = \max\bigl(B_c / \beta(p),\; W_c / (p\,\pi)\bigr),
\]
since $\beta(p)$, the peak host-to-device bandwidth with $p$ cores, and $\pi$, the peak throughput of one core, are upper bounds; \Cref{fig:roofline} shows how this bound moves with $p$ and $B_c$.
A core count is searched only if $\underline{L}_c(p) < L_c(0)$, where $L_c(0)$ is a nominal roofline estimate of the operator on the host, scaled by an efficiency factor $h_{\mathrm{eff}}$ calibrated on the machine (\Cref{sec:eval:method}).
Since the host model is an estimate rather than an upper bound, this screen could in principle discard a core count at which the device would outperform the real host.

\begin{figure}
  \includegraphics[width=\columnwidth]{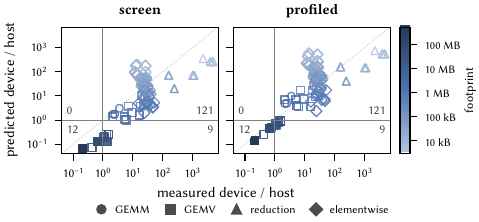}
  \Description{Scatter plot of measured against predicted device-to-host latency ratios for the kernels of the end-to-end models, with quadrants separating correct and incorrect offloading decisions.}
  \caption{Measured against predicted device/host latency ratio of each kernel class in the models of \Cref{sec:eval:e2e}, at the screen (left) and after the search (right). Filled markers: classes placed on the device; numbers: classes per quadrant.}\label{fig:eval:gate_scatter}
\end{figure}

\Cref{fig:eval:gate_scatter} checks the screen against measurements on the kernel classes of the models of \Cref{sec:eval:e2e}.
Each panel is split in four quadrants, the confusion matrix of the gate: the bottom row is where the gate deems an offload profitable and the left column where it actually is, so good decisions lie in the bottom-left and top-right quadrants, and the distance to the diagonal is the margin of the decision.
The screen (left panel) is conservative by construction: it rejects no profitable class, so no profitable offload is lost before the search.
It already settles \gateScreenHostKept{} of the \gateClasses{} classes, which are never searched.
In exchange, it admits \gateScreenOffloadLoses{} classes that are slower on the device than on the host, since no configuration reaches the peak bandwidth and throughput that the bound assumes.

A core count that passes may still underperform once searched, so after the searches we drop every point that the host or a smaller count dominates, i.e., every $p$ with $L_c(p) \ge L_c(p')$ for some $0\leq p' < p$.
The remaining profile thus outperforms the host and strictly decreases with $p$.
A class whose profile ends up empty stays on the host, and the allocation may keep other classes there too, if their cores are better spent elsewhere.
The main purpose of this filter is to make the profiles monotone for the allocation, not to correct the screen.
With the estimated latency of the search pick in place of the bound (right panel), the predictions move onto the diagonal, but no class changes quadrant, so the \gateProfiledOffloadLoses{} false positives of the screen remain.
They are all near-ties, predicted at least \gateProfiledLosesPredMinX{} of the host's time and measured at most \gateProfiledLosesMeasMaxX{}, within the error of the cost model (\Cref{sec:eval:fidelity}), and the profitable classes are predicted in the same range, so no threshold on the estimate would separate them.
Offloading one of them loses at most \qty{\gateProfiledLosesMaxMs}{\milli\second} per execution, and the allocation still weighs it against keeping its cores for other classes.

\subsubsection{Constraint program}
We solve the allocation exactly, as a constraint program over the profiles.
Each node $v$ of class $c$ is placed either on the host or in a group $g$, a set of nodes that share $P_g$ device cores, where $P_g$ must be a core count in the profile of every class in the group.
In a group, $v$ runs for $d_v = L_c(P_g)$ and holds $R_c(P_g, l)$ resident and $D_c(P_g, l)$ dynamic bytes at each level $l$; on the host it runs for $d_v = L_c(0)$.
With $s_v$ the start time of $v$, the model requires that
\begin{itemize}
  \item a node starts after its predecessors have finished, $s_v \ge s_u + d_u$ for every edge $u \to v$ of the graph;
  \item nodes that share a group, or the host, run one at a time in program order, which is how the runtime issues them, and a group pays the switch between consecutive nodes: $s_v \ge s_u + d_u + \textsc{Switch}(u, v)$, as well as the switch from its last node back to its first, which the next inference pays;
  \item the placements satisfy constraints~\labelcref{crow:gridcap,crow:coresidency}.
\end{itemize}
The objective is the makespan, $\max_v\, (s_v + d_v)$.
Only the placements are combinatorial: once they are fixed, the earliest start times are one longest-path computation over the graph with each group's program-order edges added, weighted by \textsc{Switch}.
Both capacity constraints are linear in the placements: constraint~\ref{crow:gridcap} sums the counts chosen, and the maximum in constraint~\ref{crow:coresidency} is one auxiliary variable per group and level, bounded below by the dynamic footprint of every node in the group.
We solve the model with CP-SAT~\cite{ortools}.

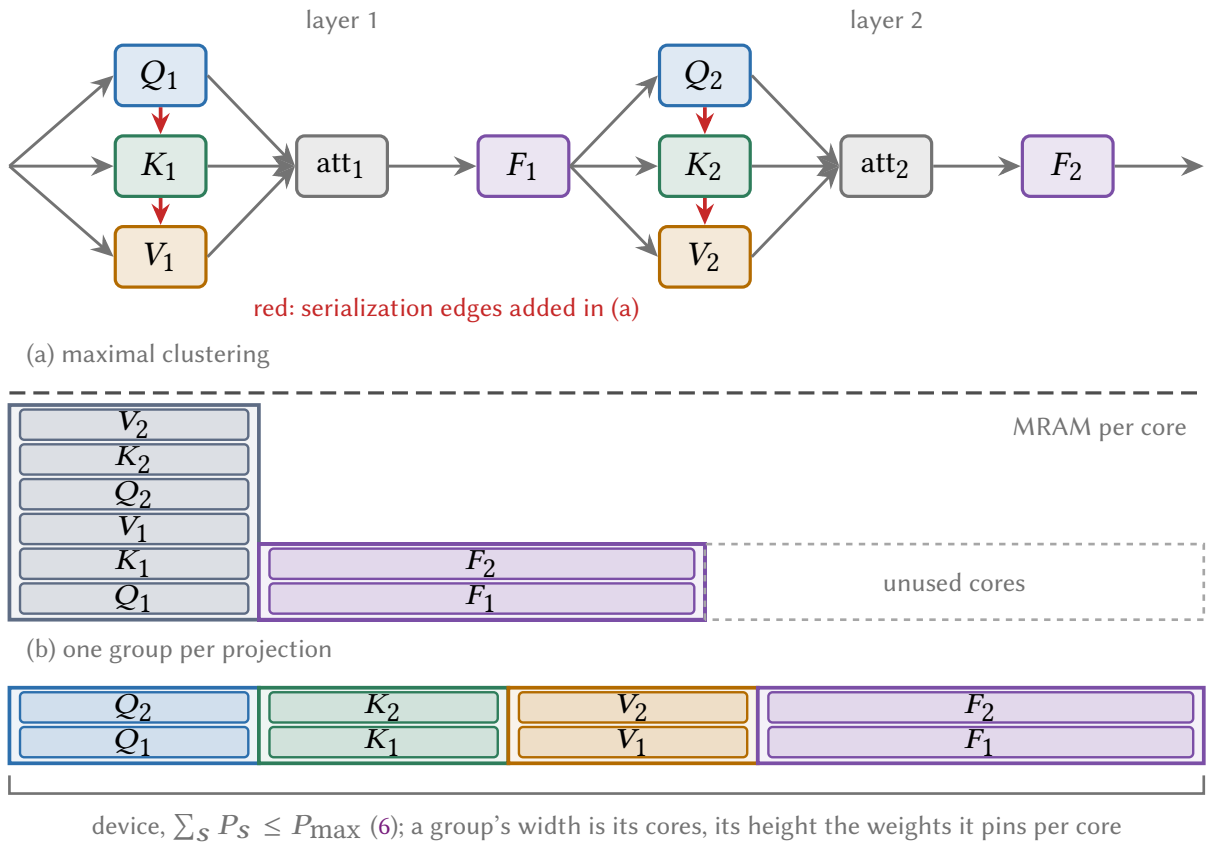
\begin{figure}
  \centering
  \definecolor{grpQ}{HTML}{2C6FAD}
\definecolor{grpK}{HTML}{2E7D5B}
\definecolor{grpV}{HTML}{B36B00}
\definecolor{grpF}{HTML}{7B4FA6}
\definecolor{grpC}{HTML}{5E6C84}   %
\definecolor{serE}{HTML}{C62828}   %

\begin{tikzpicture}[
    font=\scriptsize,
    op/.style={rounded corners=1.5pt, draw=#1, fill=#1!15, line width=0.6pt,
      minimum width=6mm, minimum height=4mm, inner sep=0.5pt},
    host/.style={rounded corners=1.5pt, draw=black!55, fill=black!8,
      line width=0.6pt, minimum width=6mm, minimum height=4mm, inner sep=0.5pt},
    dep/.style={draw=black!55, line width=0.55pt,
      -{Stealth[length=1.5mm,width=1.3mm]}},
    ser/.style={draw=serE, line width=0.7pt,
      -{Stealth[length=1.4mm,width=1.2mm]}},
    seg/.style={draw=#1, fill=#1!8, line width=0.7pt},
    lab/.style={font=\tiny\sffamily, text=black!55},
  ]
  \newcommand{\slab}[5]{%
    \draw[draw=#1, fill=#1!22, rounded corners=0.8pt, line width=0.45pt]
      ({#2+0.07}, {0.04+0.23*#4}) rectangle ({#3-0.07}, {0.24+0.23*#4});
    \node[font=\tiny, inner sep=0pt] at ({(#2+#3)/2}, {0.14+0.23*#4}) {#5};}

  \coordinate (in) at (-0.55, 0);
  \node[op=grpQ] (q1) at (0.45,  0.6) {$Q_1$};
  \node[op=grpK] (k1) at (0.45,  0)   {$K_1$};
  \node[op=grpV] (v1) at (0.45, -0.6) {$V_1$};
  \node[host]    (a1) at (1.65,  0)   {att$_1$};
  \node[op=grpF] (f1) at (2.85,  0)   {$F_1$};
  \node[op=grpQ] (q2) at (4.05,  0.6) {$Q_2$};
  \node[op=grpK] (k2) at (4.05,  0)   {$K_2$};
  \node[op=grpV] (v2) at (4.05, -0.6) {$V_2$};
  \node[host]    (a2) at (5.25,  0)   {att$_2$};
  \node[op=grpF] (f2) at (6.45,  0)   {$F_2$};
  \coordinate (out) at (7.35, 0);

  \foreach \t in {q1,k1,v1} \draw[dep] (in) -- (\t.west);
  \foreach \s in {q1,k1,v1} \draw[dep] (\s.east) -- (a1.west);
  \draw[dep] (a1) -- (f1);
  \foreach \t in {q2,k2,v2} \draw[dep] (f1.east) -- (\t.west);
  \foreach \s in {q2,k2,v2} \draw[dep] (\s.east) -- (a2.west);
  \draw[dep] (a2) -- (f2);
  \draw[dep] (f2) -- (out);

  \draw[ser] (q1.south) -- (k1.north);
  \draw[ser] (k1.south) -- (v1.north);
  \draw[ser] (q2.south) -- (k2.north);
  \draw[ser] (k2.south) -- (v2.north);

  \node[lab] at (1.65, 0.95) {layer 1};
  \node[lab] at (5.25, 0.95) {layer 2};
  \node[lab, text=serE, anchor=west] at (0.95, -0.95)
    {red: serialization edges added in (a)};

  \begin{scope}[yshift=-3.00cm]
    \node[lab, anchor=south west] at (-0.55, 1.55) {(a) maximal clustering};
    \draw[seg=grpC] (-0.55, 0) rectangle (1.10, 1.42);
    \foreach \w [count=\i from 0] in {$Q_1$,$K_1$,$V_1$,$Q_2$,$K_2$,$V_2$}
      \slab{grpC}{-0.55}{1.10}{\i}{\w}
    \draw[seg=grpF] (1.10, 0) rectangle (4.05, 0.50);
    \slab{grpF}{1.10}{4.05}{0}{$F_1$}
    \slab{grpF}{1.10}{4.05}{1}{$F_2$}
    \draw[black!35, line width=0.5pt, dash pattern=on 1.2pt off 1.2pt]
      (4.05, 0) rectangle (7.35, 0.50);
    \node[lab] at (5.70, 0.25) {unused cores};
    \draw[black!70, line width=0.6pt, dash pattern=on 3pt off 1.5pt]
      (-0.55, 1.50) -- (7.35, 1.50);
    \node[lab, anchor=north east] at (7.35, 1.45) {MRAM per core};
  \end{scope}

  \begin{scope}[yshift=-3.95cm]
    \node[lab, anchor=south west] at (-0.55, 0.55) {(b) one group per projection};
    \foreach \c/\xa/\xb/\n in {grpQ/-0.55/1.10/Q, grpK/1.10/2.75/K,
                               grpV/2.75/4.40/V, grpF/4.40/7.35/F} {
      \draw[seg=\c] (\xa, 0) rectangle (\xb, 0.50);
      \slab{\c}{\xa}{\xb}{0}{$\n_1$}
      \slab{\c}{\xa}{\xb}{1}{$\n_2$}
    }
    \draw[black!55, line width=0.5pt]
      (-0.55, -0.08) -- ++(0, -0.12) -- (7.35, -0.20) -- ++(0, 0.12);
    \node[lab, anchor=north] at (3.40, -0.22)
      {device, $\textstyle\sum_s P_s \le P_{\max}$ (\ref{crow:gridcap}); a group's width is its cores, its height the weights it pins per core};
  \end{scope}
\end{tikzpicture}
  \Description{A two-layer transformer block drawn as an operator graph, with two allocations shown below it. Host operators are grey. In the first allocation, all six projections share one narrow group of cores, and red edges show the serializations this adds. In the second, each projection gets its own group, shared by the same projection in both layers and coloured to match the graph.}
  \caption{Two allocations of a two-layer transformer block.
  Grey operators stay on the host; below the graph, a group's width is its core count and its height the weights it pins on each core, bounded by the MRAM of a core (dashed line).
  (a) All six projections share one group; red edges are the serializations this adds.
  (b) One group per projection, shared across layers, coloured in the graph.}
  \label{fig:scope-merging}
\end{figure}

\Cref{fig:scope-merging} illustrates the trade-off the allocation weighs.
The six projections form one class and could share a single group (a), which uses the fewest cores but runs the independent projections of a layer one after another.
Alternatively, each projection can get its own group (b), shared only with the same projection of successive layers, which never overlap, i.e., the projections of a layer then run concurrently, but each on only a fraction of cores. Which option is faster, depends on the kernel costs at each core count, and this is what the solver decides.

Contention on the host memory bus between groups that transfer concurrently is not modelled. With weights resident, these transfers carry only activations, which compared to program reloads (which our allocation removes) are much shorter and the predicted latencies match closely the measured latencies. %
Also, when a producer and a consumer share a group, their intermediate could in principle stay on the device.
We do not keep it there, since the constraint that would express it multiplies the space, and intermediates are a small share of the transfer volume in the workloads we target (\Cref{sec:eval:e2e}).

\subsubsection{Rolling repeated layers}\label{sec:impl:alloc}
Frontends such as \texttt{torch.export} emit every transformer block separately, so the decode step of Llama-2 7B has \rollingUnrolledNodes{} nodes to place, and proving an optimal allocation of that graph, an NP-hard problem, takes \rollingUnrolledMinutes{} minutes.
We therefore first re-roll the layer loop: the copies of a node across layers become one node in the IR, placed on a single group, and the solver works on a graph with one copy of each layer: \rollingRolledNodes{} nodes to place for Llama-2 7B.
In \Cref{fig:scope-merging}, $Q_1$ and $Q_2$ become $Q$, and likewise for $K$, $V$ and $F$, so both allocations remain possible, and as in (b) the shared group costs the copies no latency unless their stacked weights no longer fit in the MRAM of a core.
Since rolling forces all copies on the same group, the optimum of the rolled graph can be worse than that of the unrolled one, but \Cref{sec:eval:cost} shows that the two coincide on all our models.

\subsection{Code generation for \upmem}\label{sec:impl:codegen}

Most of the \upmem code generation builds on \cinmcompiler~\cite{cinm2024}, but its kernels and transfers required several changes to be competitive.
\cinmcompiler builds constant operands, such as the zero-initialized accumulator of a matrix product, on the host and scatter them on the device. \thiscompiler instead materializes them on the device. %
Since this happens in \cnm, every \cinmcompiler backend benefits from it.
Transfers are lowered to the UPMEM SDK routine that fits their transfer pattern, for instance a broadcast, and each routine's latency is modelled separately by the procedure of \Cref{sec:impl:costmodel}.

\upmem kernels profit massively from loop unrolling~\cite{chmielewski2025UPMEMUnleashedSoftware}, but the SDK's compiler unrolls greedily and spills registers to the tasklet stack, which lives in WRAM.
Spills are completely wasted, as loading a spilled variable costs the same as loading it from its original location, which is also in WRAM, but a spill additionally costs a store to WRAM.
More importantly, a kernel that spills can outgrow the stack size $S$ reserved by constraint~\ref{crow:capacity}, and its configuration then turns out infeasible long after the space was built.
We therefore bound unroll factors by register pressure of the loop body to keep spills to a minimum, and avoid IR transformations that would extend the liveness range of values, such as loop invariant code motion.

We also extended the runtime with an asynchronous mode, in which transfers and launches on disjoint groups of DPUs may overlap with each other and with host computation.

\section{Evaluation}\label{sec:eval}
\subsection{Experimental setup}\label{sec:eval:method}

We run our experiments on a server machine with two Intel Xeon Silver 4216 CPUs (\qty{2.10}{\giga\hertz}) totalling 32 cores, \qty{44}{\mega\byte} of L3 cache, and \qty{256}{\giga\byte} of DDR4 RAM running at \qty{2400}{\mega\transfer\per\second}.
The system has 20 UPMEM v1A PIM modules, totalling 40 ranks of 64 DPUs (2546 functional DPUs), running at 350 MHz.
For a fair comparison with ATiM~\cite{shin2025ATiMAutotuningTensor}, we set the maximum DPU budget to 2048.

\paragraph{Host model}
Our graph allocation experiments model the host with its nominal i32 peak, \qty{\hostPeakTops}{\tera\unit{op}\per\second}, and its nominal DRAM bandwidth, \qty{\hostDramGBps}{\giga\byte\per\second}, over all cores and both sockets.
This bandwidth is low for a dual-socket server, because 10 of its 12 memory channels hold PIM modules, which leaves the host two DDR4-2400 channels.
We nevertheless compare against this host, because the question we study is how to use a CNM system once it is installed, and on such a system the host keeps only the channels the PIM modules leave it.
We calibrate the host efficiency factor on the kernels of our end-to-end models that use more than \qty{\hostEffCalibMB}{\mega\byte} of data ($n=\hostEffCalibKernels$): we compile them with TVM, run them with cold caches and their operands spread over both sockets, as the models' weights are, and compare their latency to the roofline.
Run alone, they reach \hostEffCalibLo{} to \hostEffCalibHi{} of it (median \hostEffCalibMedian), but only 0.27 to 0.48 in our end-to-end binaries, beside the DPU runtime (\Cref{sec:eval:e2e}).
We credit the host with \hostEff, the highest factor a kernel reached beside the DPUs in an earlier allocation, Llama~3's classifier, which our allocations now offload.
This is still above every kernel we measure beside the DPUs, so offloading has to beat a host better than the one it runs next to.
It also sits at the bottom of the range over which the screen (\Cref{sec:impl:gate}) takes the decisions it takes for the host at its standalone best, from \hostEffStableLo{} to \hostEffStableHi, the host at its nominal bandwidth.
The factor still decides the check after the search: at \hostEff, \gateProfiledOffloadLoses{} of the classes it admits run slower on the DPUs than on the host alone (\Cref{fig:eval:gate_scatter}).

\paragraph{Comparison baselines}
We compare single operators against \textbf{ATiM}~\cite{shin2025ATiMAutotuningTensor}, a state-of-the-art TVM-based autotuner for \upmem, which measures up to 1000 tuning trials on the device.
We run its search ourselves, on the operands and under the cache state of our measurement protocol, so that it ranks its candidates as they are later measured.
Our search instead scores candidates with our cost model: 512 candidates per operator in \Cref{sec:eval:singleop}, and 350 per class and core count when profiling models in \Cref{sec:eval:e2e}.
CPU baselines are tuned by \textbf{TVM}~\cite{chen2018TVMAutomatedEndtoEnd}'s MetaSchedule with a budget of up to 300 trials, and run in TVM's runtime with 32 threads.
In \Cref{sec:eval:e2e}, we compare our compiler against \textbf{PIM-LLM}'s~\cite{kim2025AcceleratingLLMsUsing} approach, by implementing its DPU pooling strategy in \cinm's \upmem runtime library, and optimizing operator by operator.
We also reimplement \textbf{OptiPIM}'s~\cite{liu2025OptiPIM} ILP knapsack formulation to compare to their allocation method.
To replicate their approach, we use a linear cost model calibrated on the same data as our transfer cost model with the least squares method.

\paragraph{Workloads}
In~\Cref{sec:eval:singleop} we use the seven operators and the input sizes of \atim's evaluation (\S6 and Table~3 of~\cite{shin2025ATiMAutotuningTensor}): vector addtion (VA), reduction (RED) and matrix-vector multiplication (MTV) from the \prim suite~\cite{gomezluna2021prim}, and GEVA, TTV, MMTV and GEMV, which \atim implements in the style of \prim.
All of them use 32 bit integers as the datatype.
In the end-to-end benchmarks, we use several models (LLaMA-2, LLaMA-3, RoBERTa) in different sizes.
Since the UPMEM hardware only supports integer types natively, all models are quantized using TVM's w8a8 quantization method.
Multiplication and accumulation is done in i32 in all those models; this is why our host model uses the i32 peak throughput. %

\paragraph{Measurement protocol}
We allocate UPMEM ranks alternately on the two NUMA nodes and place all host buffers with the interleaved policy of libnuma, to limit remote page accesses, since this has a major impact on transfer speed~\cite{chmielewski2025UPMEMUnleashedSoftware}.
This holds for every compared system: the harnesses of \prim and \atim, which we modified to implement this policy, and the CPU baselines.
The CPU reads its operands through both of the host's DRAM channels.
A process runs 2 warm-up and 5 timed iterations, and every number we report is the median over at least 8 processes: 8 for a single configuration, and 2 per search seed where we aggregate over seeds (16 seeds per operator in \Cref{sec:eval:singleop}, 8 per program in \Cref{sec:eval:multiop}).
The single- and multi-operator benchmarks use the synchronous mode of the runtime (\Cref{sec:impl:codegen}), which allows for precise attribution of the runtime, and the end-to-end workloads use the asynchronous one.
Single- and multi-operator benchmarks are measured with cold caches: we evict the host's caches before every timed call, for the device implementations and the CPU alike, and nothing is evicted while a program runs.
The searches that measure their candidates, \atim's and TVM's for the CPU baselines, time them the same way.
For the composed estimates of the end-to-end benchmarks, host kernels are tuned by TVM, and each of their arguments is kept cold or warm according to a reuse-distance analysis, to match the cache state we expect it to have in the program.
The measured CPU reference is a binary of the same program with every operator on the host, through the same TVM kernels (\Cref{sec:eval:e2e:host}).
We fill buffers with random numbers drawn uniformly between 0 and 50, because the latency of multiplications on \upmem is data-dependent.
Scalar factors in the GEVA and GEMV micro-benchmarks are the same for all compared compilers, for the same reason.

\subsection{Cost model fidelity}\label{sec:eval:fidelity}
The search depends on how the combined model ranks configurations, which on the samples of \Cref{fig:eval:fidelity} it does with a Spearman $\rho$ of \fidelityRho{} on average (Fisher-z), minimum \fidelityRhoMin.
Among only the top \fidelityTopCount{} configurations of each sample, $\rho$ drops to \fidelityRhoTop{} on average (from \fidelityRhoTopMin{} to \fidelityRhoTopMax{}, lowest on RED at every size), indicating that the model struggles to order near-ties near the optimum.
These misrankings rarely cost anything, however.
The model's top pick is the sample's best in \fidelityPickExact{} of \fidelityFunctions{} functions, and within measurement noise of it in \fidelityPickTies{}, RED included.
The worst top pick is \fidelityPickRegretMax\% slower than the sample's best.

\subsection{Single-operator benchmarks}\label{sec:eval:singleop}
\begin{figure*}
  \includegraphics[width=\textwidth]{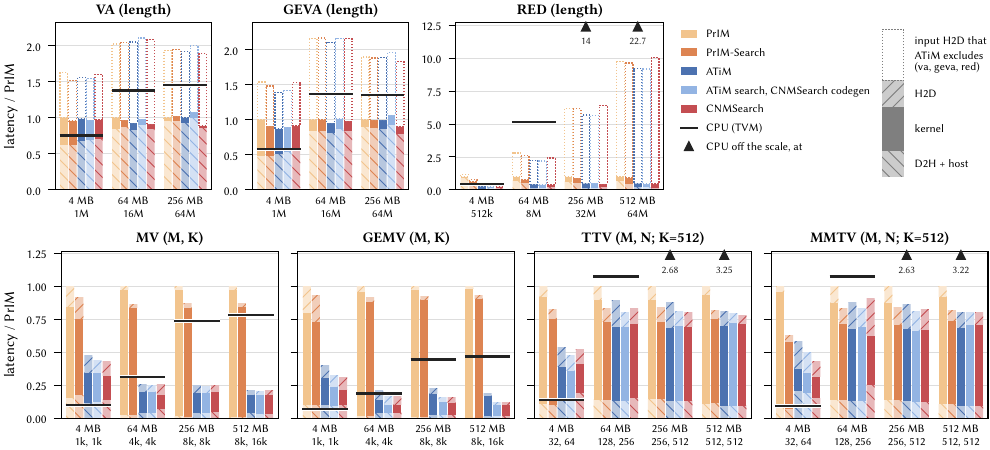}
  \caption{Latency breakdown by operator, normalized to \prim}
  \Description{Latency breakdown of single-operator benchmarks, normalized to \prim.}
  \label{fig:eval:singleop-latency}
\end{figure*}

\Cref{fig:eval:singleop-latency} compares \thiscompiler against \prim~\cite{gomezluna2021prim}, \prim with a grid search over its parameters (\prim-Search, as implemented by \cite{shin2025ATiMAutotuningTensor}), and \atim~\cite{shin2025ATiMAutotuningTensor} on the benchmarks of \atim's evaluation.
To separate the quality of a schedule from that of the code generator, we also compile the configuration \atim selects with our own code generator.
We follow \atim's convention to select which operands are static, so the matrix operands are resident on the device before the timed region starts.
For VA, GEVA and RED, \atim also excludes the transfer of the input vectors, although these operators have no operand to reuse.
We show this transfer as dotted bars and leave it out when comparing device implementations, but include it when comparing against the CPU.

\paragraph{Comparison with \atim}
Over the \singleOpOverAtimAllCount{} benchmark configurations, \thiscompiler is faster than \atim by \singleOpOverAtimAllPct\% on average, slower on \singleOpOverAtimAllSlowerCount{} of them, by at most \singleOpOverAtimAllWithinPct\% (\singleOpOverAtimAllWorstFn).
The gain comes mostly from the matrix benchmarks (\singleOpOverAtimMatrixPct\%, against \singleOpOverAtimVectorPct\% on the vector benchmarks).
Compiled by the same pipeline, the configurations our search finds are \singleOpOverAtimScheduleAllPct\% faster than \atim's (\singleOpOverAtimScheduleMatrixPct\% on matrix and \singleOpOverAtimScheduleVectorPct\% on vector benchmarks), so a search that never measures on the device finds schedules comparable to an autotuner with twice the sample budget.
The rest of the difference comes from code generation: ours produces faster matrix kernels, mostly because of the spill-aware unrolling, but slower VA and GEVA kernels than \atim's.
Our search is also stable: across \singleOpSeeds{} seeds, all seeds select the same configuration on \singleOpSeedsAgreeFns{} of the \singleOpSeedFns{} benchmarks, and at most \singleOpSeedsSplitMaxConfigs{} distinct ones on the others.

\paragraph{Comparison with the CPU}
For the vector benchmarks, counting the input transfer changes the comparison with the host considerably.
Without it, RED at \qty{\singleOpRedLargestMB}{\mega\byte} runs \singleOpRedLargestOverCpuX\xtimes faster than the CPU with our code and \singleOpRedLargestAtimOverCpuX\xtimes with \atim's.
This is comparable to the the 23.3\xtimes \atim reports on its machine, given their benchmark suite did not take perform NUMA-aware allocation and therefore used about half the available bandwidth.
With the operand transfer accounted for, the speedups drop to \singleOpRedLargestOverCpuWithInputsX\xtimes and \singleOpRedLargestAtimOverCpuWithInputsX\xtimes.
Over the vector benchmarks, the geometric-mean speedup over the CPU drops from \singleOpVectorOverCpuX\xtimes to \singleOpVectorOverCpuWithInputsX\xtimes for \thiscompiler, and from \singleOpVectorAtimOverCpuX\xtimes to \singleOpVectorAtimOverCpuWithInputsX\xtimes for \atim.
These operators touch each input element once, so the transfer is not amortized.
The speedups of \atim's evaluation are therefore only reachable when the inputs are already on the device, which for these operators means that a producer left them there.
This is the residency argument of \Cref{sec:intro}.

\subsection{Multi-operator benchmarks}\label{sec:eval:multiop}
\begin{figure*}
  \includegraphics[width=\textwidth]{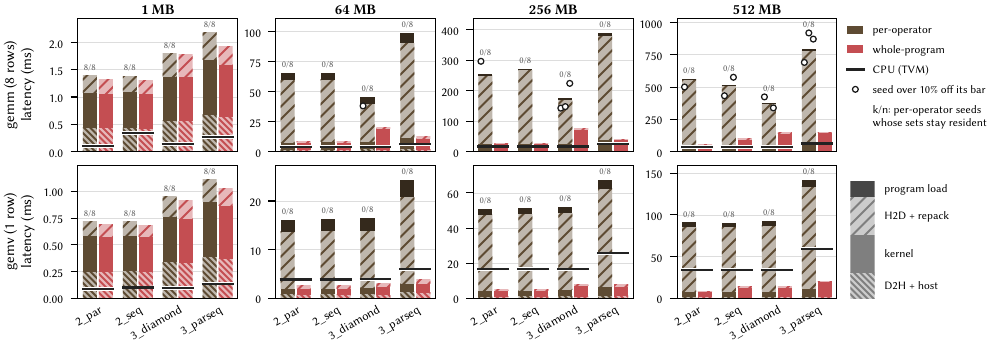}
  \Description{Bar chart of latency on multi-operator benchmarks for per-operator and graph-level allocation, with a CPU reference. Dots mark the seeds that land more than 10\% from their bar.
  }
  \caption{Latency comparison of per-operator and graph level allocation on multi-operator benchmarks. Bars: mean over 8 search seeds; dots: seeds more than 10\% off their bar.}
  \label{fig:eval:multiop}
\end{figure*}

\Cref{sec:eval:singleop} showed that our search finds good schedules for isolated operators.
We now look at programs with several operators, to find out when tuning each operator separately is no longer enough.
The workloads are listed in \Cref{tab:eval:multiop-workloads}.
Each comes in an MV version, operating on a single activation row, and an MM version, operating on a batch of eight. %
We compare two compilation strategies, both using the same code generator, cost model and search.
In the \emph{per-operator} approach, each node is searched independently for minimum latency, as in PIM-LLM~\cite{kim2025AcceleratingLLMsUsing}.
Consecutive nodes may then end up on overlapping DPU sets, and pay program load and weight scattering at every execution.
In the \emph{whole-program} approach, the allocation minimizes total latency under the residency constraints of \Cref{sec:residency-alloc}.
Each bar in \Cref{fig:eval:multiop} is the mean of 8 search seeds; a dot marks a seed more than 10\% away from it, beyond the measurement noise.

\begin{table}
  \centering
  \caption{Multi-operator workloads, in their MV versions; uppercase tensors are static. In the MM versions, $x$ holds eight vectors and the join $yz$ is a matrix product instead of an elementwise one.}
  \label{tab:eval:multiop-workloads}
  \begin{tabular}{ll}
    \toprule
    Workload & Operators \\ \midrule
    \texttt{2\_par} & $y = Ax$, $z = Bx$ \\
    \texttt{2\_seq} & $y = Ax$, $z = By$ \\
    \texttt{3\_parseq} & $y = Ax$, $z = By$, $t=Cx$ \\
    \texttt{3\_diamond} & $y = Ax$, $z = Bx$, $t=yz$ \\
    \bottomrule
  \end{tabular}
\end{table}

For the \qty{1}{\mega\byte} workloads, both approaches give the same results, as the per-operator search can pick DPU groups that are small enough to coexist.
With larger weights or more operators, this no longer happens, as the per-operator search produces overlapping groups and evictions.
In these \multiOpCellsAlwaysEvictingCount{} cases, the kernels scheduled by the per-operator strategy are \multiOpKernelPerOpSpeedupEvictedPct\% faster (geometric mean), because each operator gets a larger share of the DPUs.
The whole-program strategy is nevertheless up to \multiOpTotalGraphSpeedupMaxX{}\xtimes faster (\multiOpTotalGraphSpeedupEvictedX{}\xtimes on average).
Most of the difference is caused by rescattering the weights again, which grows with weight size, while reloading the program has a fixed cost of about \qty{8}{\milli\second}.
The whole-program allocation therefore has to accept slower kernels in exchange for keeping the weights resident.
It also makes results more stable across seeds, with a spread of \multiOpGraphSpreadEvictedX\xtimes instead of \multiOpPerOpSpreadEvictedX\xtimes.

The horizontal line in \Cref{fig:eval:multiop} is the CPU baseline.
On the MV workloads, the CPU is limited by DRAM bandwidth: it reads \qty{1}{\giga\byte} of weights in \qty{35}{\milli\second}, or about \qty{30}{\giga\byte\per\second} of the host's \qty{\hostDramGBps}{\giga\byte\per\second}.%
The DPUs have much more bandwidth to their banks, but scattering the weights to them only reaches about \qty{2}{\giga\byte\per\second}.
The device can therefore only beat the CPU if the weights are already resident. In the latter case, the device is consistently faster on the MV workloads at \qty{64}{\mega\byte} or more, by \multiOpMvOverCpuX{}\xtimes on average (geometric mean).
In the MM workloads, however, the CPU reuses each weight across the eight vectors through its caches and vector units, so it is no longer limited by memory bandwidth, and the DPUs have too little compute to amortize the transfers cost.
Even with resident weights, none of the MM workloads are faster on the device than on the CPU.
The allocation must therefore also be able to leave operators on the host when they are not profitable on the device.
The offloading gate of \Cref{sec:impl:gate} takes this decision.

\subsection{End-to-end models}\label{sec:eval:e2e}

We compile \eToEModelCount{} decoder models (Llama-2 110M and 7B, Llama 3.1 8B with 1k, 4k and 16k tokens of context) and measure the latency of one decode step, with the weights loaded beforehand.

\subsubsection{Allocating the device for a whole model}\label{sec:eval:e2e:pim}

\paragraph{From OptiPIM to \thiscompiler}
\begin{figure}
  \includegraphics[width=\columnwidth]{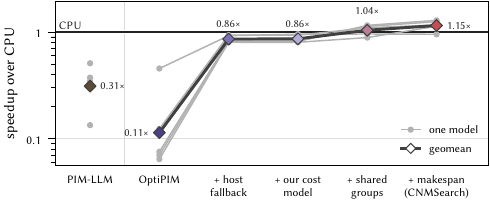}
  \Description{Ladder plot of speedup over the CPU for successive allocation strategies, from PIM-LLM and OptiPIM through host fallback, our cost model and shared groups to this work, which minimizes the makespan. Grey lines are individual models; a dark line with coloured diamonds is the geometric mean, which rises at each step, most at shared groups.}
  \caption{Speedup over the CPU of each allocation strategy. From OptiPIM on, each step changes one component.}\label{fig:eval:e2e_ladder}
\end{figure}
All strategies use our code generator and only differ in how they allocate the device.
\emph{PIM-LLM} runs each linear layer on all DPUs in turn, with the configuration found by our search, and scatters the layer's weights at every call.
It profiles each layer on both the device and the host, and keeps it on the faster one.
In PIM-LLM's own evaluation, this check offloads every linear layer of OpenLLaMA 7B, but there each call processes a 128-token prompt, so every scattered weight serves 128 rows.
In batch-1 decode, as here, it serves only one.
Our host streams its weights from DRAM at up to \qty{\hostDramGBps}{\giga\byte\per\second}, while scattering them to the device reaches only about \qty{2}{\giga\byte\per\second} (\Cref{sec:eval:multiop}), so a layer scattered at every call cannot win.
PIM-LLM's check would therefore keep every linear layer on the host, so we show its allocation with all of them offloaded instead.
\emph{OptiPIM} gives each linear layer its own DPU group, sized with its linear cost model by an exact knapsack over the unrolled graph.
We then bring OptiPIM closer to our approach one step at a time, as on the x-axis of \Cref{fig:eval:e2e_ladder}.
We let it leave layers on the host intelligently using our host model, then replace its cost model with our profiles and gate, then let operators share groups, and finally minimize the makespan instead of running a knapsack, which gives \thiscompiler.
We compose latencies along the critical path from TVM host times and measured device kernels, benchmarked standalone for every strategy but \thiscompiler.
For the latter, the numbers are measured end-to-end from the binary our compiler produces.

With a 2048 DPU budget, our allocation is \eToEOverOptiPimBestX\xtimes faster than the best OptiPIM variant (up to \eToEOverOptiPimBestMaxX\xtimes) and \eToEOverOptiPimPublishedX\xtimes faster than OptiPIM as published, the first point of the ladder (geometric means).
PIM-LLM as published runs at the speed of the host, since its check keeps every layer there, and its allocation with every layer offloaded is \eToEOverPimLlmX\xtimes slower than ours.

PIM-LLM's allocation keeps no weights on the device, so it spends most of its time in transfers, like the per-operator arm of \Cref{sec:eval:multiop}.
OptiPIM keeps all weights resident, but since every operator needs its own group, each gets only 8 to 16 DPUs.
With about \qty{0.6}{\giga\byte\per\second} of MRAM bandwidth per DPU, 16 DPUs read their weights more slowly than the host reads them from DRAM, so such groups cannot beat the host even on memory-bound operators.

Allowing the host keeps every layer on the host except the classifier, which gets all DPUs.
Yet it stays below the CPU (\eToELadderHostFallbackX\xtimes), because host kernels run on average \eToEHostBesideDpusSlowdownX\xtimes slower in a binary that drives the DPUs than in the host-only binary (\eToEHostBesideDpusSlowdownMinX{} to \eToEHostBesideDpusSlowdownMaxX\xtimes across models, \Cref{sec:eval:e2e:host}).
At the host-only binary's times, the same allocation reaches \eToELadderHostFallbackHostOnlyX\xtimes.
This is the largest step of the ladder: checking whether offloading pays is worth more than any refinement of how the device is used.
With one group per operator, a better cost model has little to work with (\eToELadderOurCostModelX\xtimes).
It allows finding a few more layers that would pay off on large groups, but with one group per operator, only a handful of large groups fit on the device.
Sharing groups lifts this limit, because the same layer in successive transformer blocks never runs concurrently, so all its copies can share one large group with their weights stacked.
This takes the speedup from \eToELadderOurCostModelX\xtimes to \eToELadderSharedGroupsX\xtimes.
Minimizing the makespan instead of the sum of latencies, with the same sharing, adds another \eToEMakespanOverSharedPct\% and reaches \eToELadderMakespanX\xtimes: up to \eToEMakespanOverSharedMaxPct\% on \eToEMakespanOverSharedMaxModel, and nothing on Llama-2 110M, which runs almost entirely on the host.
A sum of latencies charges every node in full, as if nothing overlapped, so it cannot favor an allocation whose host work and transfers overlap the device's, even when a decode step is nearly a chain.

\paragraph{Scaling with the DPU budget}\label{sec:eval:budget}
\begin{figure}
  \centering
  \includegraphics[width=\columnwidth]{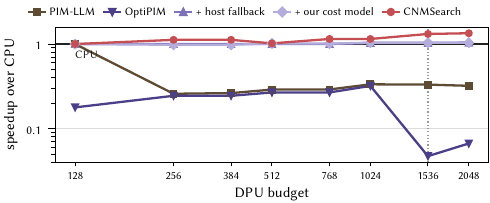}
  \Description{Line plot of speedup over the CPU, for varying DPU budget, with one line per strategy.}
  \caption{Speedup over the CPU as the DPU budget grows (Llama 3.1 8B, 1k). Composed from standalone kernel benches for every strategy and budget.}\label{fig:eval:e2e_budget}
\end{figure}
\Cref{fig:eval:e2e_budget} repeats the allocation of Llama 3.1 8B (1k) with fewer DPUs.
\thiscompiler is never slower than the host alone, and reaches \eToEBudgetMaxX\xtimes on 2048 DPUs; with \eToEBudgetBeatsAllDpus{} DPUs, it already beats every other strategy given all 2048.
PIM-LLM and OptiPIM are never faster than the host.
On a single DIMM (128 DPUs), no operator is faster on the DPUs than on the host, even run concurrently, so \thiscompiler keeps the whole model on the host.
The speedup still grows up to 2048 DPUs, since each DPU added brings the bank bandwidth and compute for its share of the weights.
Capacity does not limit this: the weights kept on the device fill \eToEBudgetMramPct\% of the MRAM of 2048 DPUs.

Below 1288 DPUs, OptiPIM cannot keep its 161 linear layers resident with at least 8 DPUs each, so it splits the model into groups of operators that run in turn, each loading its weights first, and weight transfers dominate the run time, as for PIM-LLM.
With more DPUs, OptiPIM chooses to keep weights resident on groups of 8 to 16 DPUs, making it \eToEBudgetOptiPimBehindMinX{} to \eToEBudgetOptiPimBehindMaxX\xtimes slower than PIM-LLM.
In exchange, its decode steps transfer only activations, like \thiscompiler, whereas PIM-LLM streams all \qty{\eToEBudgetResidentGB}{\giga\byte} of weights on every inference.

\subsubsection{Against the host}\label{sec:eval:e2e:host}
Executed one after the other, a decode step of \thiscompiler is only \eToESequentialMinX{} to \eToESequentialMaxX\xtimes as fast as on the host alone, and its gain comes from running host and device work at the same time.

\begin{figure}
  \includegraphics[width=\columnwidth]{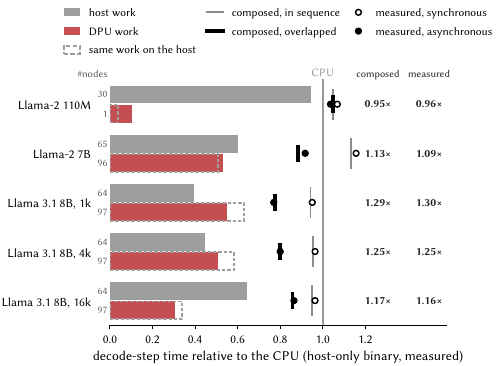}
  \Description{Per model, two horizontal bars on a scale where the CPU takes 1: the work this work leaves on the host and the time the DPUs take for the work it offloads, outlined with what the host would take for that work, with linear-layer counts. Ticks mark the composed latency in sequence and overlapped, circles the measured binary in synchronous and asynchronous mode. On the Llama 3.1 models, both overlapped marks are well left of the sequential ones.}
  \caption{Decode-step time relative to the CPU. Bars: work kept on the host and DPU time for the offloaded work (dashed: that work on the host), with node counts. Ticks: composed, sequential (thin) and overlapped (thick). Circles: measured, synchronous (hollow) and asynchronous (filled). Right: speedups.}\label{fig:eval:e2e_speedup}
\end{figure}

Measured times are divided by those of the host-only binary (\Cref{sec:eval:method}), so that the cost of calling a kernel from a binary falls on both sides.
On the 7B and 8B models, \thiscompiler offloads \eToEOffloadedOps{} of the \eToEPlaceableOps{} nodes per decode step that could be offloaded. The DPUs do that work \eToEOffloadedShareMinX{} to \eToEOffloadedShareMaxX\xtimes as fast as the host would (dashed in \Cref{fig:eval:e2e_speedup}): on Llama-2 7B they are slower, and the offloaded nodes stay there because the host meanwhile computes the rest of the step.

The binaries themselves are \eToEMeasuredOverCpuX\xtimes faster than the CPU on average and up to \eToEMeasuredOverCpuMaxX\xtimes, but slower than it on Llama-2 110M (\eToEMeasuredOverCpuMinX\xtimes).
Llama-2 110M offloads only its classifier, a near-tie of \Cref{sec:impl:gate} that runs 13\% slower on the DPUs than on the host.
Beside the DPU runtime, the host nodes of our binaries run up to \eToEHostBesideMaxX\xtimes slower than in the host-only binary (on \eToEHostBesideMaxModel).
The composition charges them their times in our binaries, and with them matches the measured binaries within \eToEComposedErrMaxPct\%.
The allocation's host model accounts for this interference only through its efficiency factor (\Cref{sec:eval:method}), and thread pinning, page placement and the SDK's own threads do not explain it.

The encoder RoBERTa-base stays entirely on the host and is not reported here, since its linear layers are matrix products on which the host wins (\Cref{sec:eval:multiop}).

\paragraph{What it takes to beat DRAM}\label{sec:eval:e2e:whatif}
The PIM modules of our server take 10 of its 12 memory channels, which could hold DRAM instead and make the host faster.
We re-solve the allocation of Llama 3.1 8B (16k) for every split of the 12 channels between DRAM and PIM modules of four ranks each, with host kernel times scaled to the DRAM channels left to the host.
With operands bound to one of the two CPU sockets of our server, effectively halving the host bandwidth, the measured kernels match this scaling within~\whatIfHostErrPct\%.
We also test faster DPU cores, speeding up the kernel part of device nodes, but not its launch and transfers.
The all-DRAM reference is the host-only binary with all 12 channels.
Solves are capped at \qty{\whatIfSolveCapS}{\second}, and retried once from the best allocation found; \whatIfOptimal{} of the \whatIfPoints{} points are proven optimal, the rest within~\whatIfMaxGapPct\%.

\begin{figure}
  \includegraphics[width=\columnwidth]{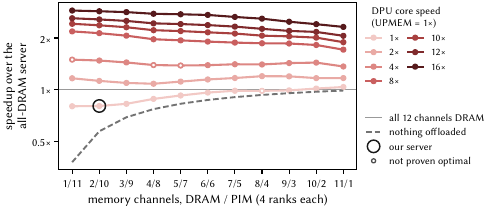}
  \Description{Lines of speedup over an all-DRAM server against the split of twelve memory channels between DRAM and PIM, one line per DPU core speed from 1x to 16x, with a dashed line for the split server with nothing offloaded. Today's cores stay at or below 1; from 2x faster cores, every split is above 1.}
  \caption{Llama 3.1 8B (16k): speedup of each split of the 12 memory channels between DRAM and PIM over all 12 as DRAM, with DPU cores 1 to 16\xtimes as fast as today's. Dashed: the split server without offloading. Ring: our benchmark server's split, with all 40 of its ranks instead of the 32 used in the rest of the evaluation. Hollow: not proven optimal.}\label{fig:eval:whatif}
\end{figure}

With today's DPUs, a memory channel is put to better use as host DRAM than as UPMEM.
Even the split with the most DRAM only reaches \whatIfTodayMaxX\xtimes, which is within the error of our host scaling, and our benchmark server's split reaches \whatIfServerX\xtimes (\Cref{fig:eval:whatif}).
Offloading does pay off on the split server itself: it runs \whatIfServerOffloadX\xtimes faster than its host alone (the gap to the dashed line).
The problem is that this host is only half as fast as the all-DRAM one.
Faster DPU cores would change this.
At 2\xtimes the current speed, every split would beat the all-DRAM server, by \whatIfTwoMinX--\whatIfTwoMaxX\xtimes.
At 8\xtimes, the margin would grow to \whatIfEightMinX--\whatIfEightMaxX\xtimes, and at 16\xtimes reach up to \whatIfSixteenMaxX\xtimes.
The faster the cores, the more channels the best split gives to PIM. %
With today's cores, none of the attention products runs faster on the DPUs than on the host.
The solver still offloads the products with the key cache at every split, because the DPUs can compute them while the host does other work.
The products with the value cache are a different story: they reduce the whole 16k context to 128 outputs, which takes the DPUs twice as long, mostly in arithmetic.
Faster cores therefore help them the most.
They are offloaded first for the heads that read a shared value cache from DRAM, and from 8\xtimes on for all heads, at which point the key products go back to the host.

\subsection{Compilation cost}\label{sec:eval:cost}
\paragraph{Searching one operator}
\atim builds each of its \atimTuneTrials{} candidates and runs it on the DPUs, while our search scores candidates on the cost model, on the host alone.
\Cref{tab:eval:walltime} compares the wall-clock time of both searches, including for ours the construction of the space.
A single search in \thiscompiler is \searchAloneOverAtimX\xtimes faster, and the gap grows with the problem size, because each of \atim's trials moves the operands to the device.
A smaller budget would not close it: in the median benchmark, \atim first measures the schedule it keeps after \atimPickBudgetPct\% of its trials, and one within 1\% of it after \atimWithinOnePctBudgetPct\%.
Since our candidates need no device, searches may also run in parallel, as when we profile a model, and \searchConcurrentCount{} of them at once take \searchConcurrentSeconds\,s each.

\begin{table}
  \centering
  \caption{Time to find a configuration, geometric means over the operators.}
  \label{tab:eval:walltime}
  \small
  \begin{tabular}{@{}lrrrrr@{}}
\toprule
 & \multicolumn{1}{c}{\atim} & \multicolumn{4}{c}{\thiscompiler} \\
\cmidrule(l){3-6}
 & \multicolumn{1}{c}{search} & \multicolumn{2}{c}{one search} & \multicolumn{2}{c}{32 at once} \\
\cmidrule(lr){3-4}\cmidrule(l){5-6}
size & min & s & speedup & s each & speedup \\
\midrule
4MB & 9.3 & 39 & 14$\times$ & 2.2 & 254$\times$ \\
64MB & 17 & 52 & 20$\times$ & 2.9 & 351$\times$ \\
256MB & 37 & 58 & 38$\times$ & 3.2 & 684$\times$ \\
512MB & 46 & 80 & 34$\times$ & 4.8 & 567$\times$ \\
\midrule
all & 22 & 54 & 24$\times$ & 3.1 & 422$\times$ \\
\bottomrule
\end{tabular}

\end{table}

\paragraph{Allocating a model}
Allocating a model takes \eToEAllocMinutes{} minutes on average, including an average of \eToESearchesPerModel{} profile searches left after the profitability screening.
Tuning each profiled class only once with \atim, at the time its search takes for that size in \Cref{tab:eval:walltime}, would occupy the device for \eToEAtimPerClassHours{} hours per model (\eToEAtimPerClassMaxHours{} for the largest), \eToEAllocOverAtimX\xtimes longer, and would still give a single schedule per class instead of the latency at every core count that the allocation needs.

\paragraph{Solving the allocation}
The constraint program is solved on the rolled graph (\Cref{sec:impl:alloc}).
It reaches the same optimum as on the unrolled graph for every model, and proves it in at most \qty{\rollingRolledMaxSeconds}{\second} on the 7B and 8B models, where the unrolled solve takes \rollingUnrolledMinMinutes{} to \rollingUnrolledMaxMinutes{} minutes.

\section{Related work}\label{sec:related}
On the hardware side, AttAcc~\cite{park2024attacc}, NeuPIMs~\cite{heo2024neupims} and L3~\cite{liu2025l3} pair a GPU or an NPU with HBM- or DIMM-based PIM and offload the attention layers, which stay memory-bound when requests are batched.
Which operators run on PIM is fixed by the design, and all three are evaluated in simulation.
On UPMEM, characterization studies~\cite{gomezluna2021prim,friesel2023full,kaist-data-transfer,chmielewski2025UPMEMUnleashedSoftware} identify host--device transfers as the main bottleneck and observe that more DPUs do not always make an application faster.

The PrIM benchmarks are hand-written UPMEM kernels, SimplePIM~\cite{simplepim} provides programming abstractions for UPMEM, and CINM~\cite{cinm2024} compiles MLIR programs to UPMEM using fixed heuristics.
In all three, the programmer decides what to offload and on how many cores.
Tensor compilers that make these decisions automatically differ first in how they evaluate a schedule.
ATiM~\cite{shin2025ATiMAutotuningTensor} builds on TVM and measures every candidate on the device.
PIM-LLM~\cite{kim2025AcceleratingLLMsUsing} uses a single generic GEMM kernel and picks its tiling with an additive model, whose constants are calibrated once for each system.
OptiPIM~\cite{liu2025OptiPIM} solves an ILP over a linear analytical model, DCC~\cite{yang2026DCCDataCentric} trains a gradient-boosted model on a profiled sample of each kernel's space, and UniNDP~\cite{xie2025UniNDPUnifiedCompilation} prunes its mapping space with a predictor built on DRAM timing parameters and evaluates mappings on its own cycle-accurate simulator of several near-DRAM architectures.
OptiPIM and DCC are evaluated on simulated HBM-PIM devices.
They also derive their schedule spaces from the indexing structure of operators, as we do, and DCC additionally supports affine index sums, which we do not.
We never run a candidate on the device either, but our cost model does not need to be linear, since it simulates the kernel and adds transfer costs calibrated once per machine.
Our search over the derived space is based on BaCO's~\cite{hellsten2023BaCOFastPortable} Bayesian optimization, which may not prove optimality, but whose objective may be arbitrary.

ATiM and DCC optimize one kernel at a time and assume its weights are already resident, and ATiM explicitly leaves optimizations across kernels to future work.
PIM-LLM runs every operator in turn on the same pool of DPUs, which means sending its weights at every call.
It decides whether to offload each GEMM by profiling it on both the device and the CPU.
PIMFlow~\cite{shin2023PIMFlowCompilerRuntime} also decides offloading per layer, splitting CNN layers between a GPU and PIM according to profiled latencies, with every layer using all PIM channels.
PIM-CARE~\cite{hwang2025PIMCARECompilerAssistedDynamic} profiles applications at several rank counts, as we profile operators at several core counts, but shares ranks between independent applications rather than between the operators of one program.
The work closest to ours is OptiPIM, which divides a budget of cores between the operators of a program and keeps their weights resident when they fit.
In OptiPIM, however, each operator runs on a separate group of cores, the objective is the sum of operator latencies rather than the critical path, and offloading is decided by operator kind before cores are allocated.
\thiscompiler takes both decisions in the same solve, and lets operators share cores, so that each group gets enough cores to match the host on large models, while minimizing the critical path lets host and device work overlap (\Cref{sec:eval:e2e}).

Device placement and parallelization planners such as Alpa~\cite{zheng2022alpa} divide accelerators between the operators or stages of a model.
Systems that run LLMs across a CPU and a GPU, such as FlexGen~\cite{sheng2023flexgen} and PowerInfer~\cite{song2024powerinfer}, decide which weights stay resident on the accelerator under a capacity constraint.
In both settings, the accelerator has memory of its own, so keeping a weight resident costs memory but no compute.
On a CNM device, a weight resident in a bank ties up the core attached to it, so residency and core allocation are one decision, which is the one \thiscompiler makes.

\section{Conclusion and future work}
\thiscompiler jointly decides which operators of a program run on a CNM device and how the device cores are divided among them, using latencies estimated without the device.
On a real \upmem system, its binaries decode transformers \eToEMeasuredOverCpuMinX{} to \eToEMeasuredOverCpuMaxX\xtimes as fast as the host CPU alone (\eToEMeasuredOverCpuX\xtimes on average), where OptiPIM's allocation is slower than the host at every core budget and PIM-LLM's keeps every layer on the host.
Sharing groups between operators that never run concurrently gives the offloaded operators enough cores to match the host, and running host and device work at the same time turns this into a gain.

With our allocation, the speedup keeps growing up to 2048 DPUs, although the model then occupies only \eToEBudgetMramPct\% of their memory, while on a single DIMM nothing is worth offloading.
For these workloads, the number of cores holding the resident weights limits the gain, not the capacity of their banks.

Because \thiscompiler estimates a whole program from a description of the device and a cost model, in minutes per model, it can compare a host and a CNM device before either exists, under the allocation a compiler would actually produce rather than an idealized mapping.
Re-solving the allocation for other splits of the server's memory channels already shows that today's DPUs lose to an all-DRAM server, but that cores 2\xtimes faster would beat it on every split.
The same method can guide the design of future CNM systems and technologies, for instance how little memory per core suffices to keep a model's weights resident and the offload profitable, or how a successor of \upmem on DDR5 would compare with its host.

\section{Acknowledgements}

Generative AI (Claude Code) was used to draft and edit passages of the text.
The authors read and approved every sentence, and rewrote or edited most of them.
It also helped write the experiment scripts, and the analysis pipelines that produced the plots.
The authors reviewed this code and checked that every reported number traces back to a measurement or a run of our cost model, and that the pipeline did not misrepresent those numbers.
All technical claims, designs and conclusions are the authors', every reference was checked against its source, and the authors take full responsibility for the correctness, originality and integrity of this work.

\bibliographystyle{ACM-Reference-Format}
\bibliography{references}

\end{document}